\documentclass[11pt,twocolumn,aip,apl,superscriptaddress,reprint]{revtex4-2}

\usepackage{graphicx,amsmath,amssymb,color}

\begin{document}

\title{Efficient antennas for graphene-based sub-terahertz detectors: slots versus bow-ties}

\author{Ya. Gershtein}
\affiliation{Programmable Functional Materials Lab, Center for Neurophysics and Neuromorphic Technologies, Moscow, 121205, Russia}
\affiliation{Center for Advanced Studies, Kulakova Street, Moscow}


\author{A. Sobolev}
\affiliation{Center for Advanced Studies, Kulakova Street, Moscow}
\author{A. Kuksov}
\affiliation{Programmable Functional Materials Lab, Center for Neurophysics and Neuromorphic Technologies, Moscow, 121205, Russia}
\author{S. Zhukov}
\affiliation{Center for Advanced Studies, Kulakova Street, Moscow}
\author{E. Zhukova}
\affiliation{Center for Advanced Studies, Kulakova Street, Moscow}
\author{M. Titova}
\affiliation{Programmable Functional Materials Lab, Center for Neurophysics and Neuromorphic Technologies, Moscow, 121205, Russia}
\affiliation{Center for Advanced Studies, Kulakova Street, Moscow}
\author{M.~Kashchenko}
\affiliation{Programmable Functional Materials Lab, Center for Neurophysics and Neuromorphic Technologies, Moscow, 121205, Russia}
\affiliation{Center for Advanced Studies, Kulakova Street, Moscow}
\author{A.~Shabanov}
\affiliation{Center for Advanced Studies, Kulakova Street, Moscow}
\author{D. A. Svintsov}
\affiliation{Center for Advanced Studies, Kulakova Street, Moscow}
\author{D. A. Bandurin}
\affiliation{Department of Materials Science and Engineering, National University of Singapore, 117575, Singapore}
\affiliation{Institute for Functional Intelligent Materials, National University of Singapore, Singapore, 117575, Singapore}

\author{E.I. Titova}
\affiliation{Programmable Functional Materials Lab, Center for Neurophysics and Neuromorphic Technologies, Moscow, 121205, Russia}
\affiliation{Center for Advanced Studies, Kulakova Street, Moscow}

\begin{abstract}
Graphene-based detectors of sub-terahertz (sub-THz) radiation have wide modulation bandwidths, yet the high sheet resistance
of graphene makes coupling to conventional antennas difficult. Here, we present a high-impedance slot antenna coupled to a two-terminal graphene rectifier with geometrically asymmetric contacts and compare its performance with that of a conventional bow-tie-coupled structure. Under identical measurement conditions, the frequency-resolved photovoltage of the slot-coupled structure is up to 50 times that of the bow-tie-coupled structure. The higher photovoltage of the slot-coupled structure is due only in part to its high radiation resistance. Even at the same ratio of rectifier resistance to antenna resistance, the slot-coupled detector has a higher response because the slot antenna has greater directivity toward the substrate.
\end{abstract}

\maketitle

As the size of electromagnetic detectors shrinks below the wavelength, antennas become essential for the radiation capture and concentration. The mismatch between the size of the rectifying element and the wavelength of the radiation is especially important in the sub-terahertz (sub-THz) range, which is of interest for ultrafast wireless communications~\cite{Sengupta_THz_electronics,Hamada_300GHz}, medical~\cite{Zaytsev_medical} and security~\cite{Muravev_security} imaging, and radio astronomy~\cite{Astronomy}. For efficient coupling of radiation, the rectifier impedance should be the complex conjugate of the antenna impedance. Most conventional planar antennas, including half-wavelength dipoles and bow-ties on a substrate, have impedances on the order of $10^2$~$\Omega$. On the contrary, efficient high-frequency rectification is often accompanied by high rectifier resistance, particularly in Schottky-barrier diodes~\cite{SBDs_folded_dipoles,InGaAsP_LD_SBDs,Knap_FWD_biasing_SBDs} and tunnel diodes~\cite{THz_tunnel_diodes} which are among most sensitive sub-THz detectors. Approaches to coupling high-impedance rectifiers to THz radiation are complex and include biasing the rectifier~\cite{Knap_FWD_biasing_SBDs}, using resonant matching circuits~\cite{InGaAsP_LD_SBDs}, and designing high-impedance antennas such as folded dipoles~\cite{SBDs_folded_dipoles} and Yagi--Uda antennas~\cite{Han_YagiUda}.

The problem of impedance matching also arises in graphene-based THz detectors~\cite{Vicarelli2012}, although their detection mechanism differs from that of semiconductor diodes. In graphene, the photovoltage arises mainly from the hot-carrier thermoelectric effect~\cite{Castilla2019,Cai2014,Dual_origin} at an induced $p$--$n$ junction~\cite{Castilla2019} or a graphene--metal Schottky junction~\cite{Cai2014}. The effect is fast because of its purely electronic nature. Reported {\it modulation} frequencies for graphene THz detectors reach tens of gigahertz~\cite{Titova2026,Koppens_6G}, and the intrinsic thermoelectric response is even faster~\cite{500GHz_telecom}. The thermopower of graphene (and hence the detector responsivity) is highest near the charge neutrality point, where the sheet resistance is on the order of several kilohms. In gapped graphene systems, including bilayers~\cite{Titova_ultralow,GBL_Thz} and moir\'e heterostructures~\cite{Knap_Moire}, both the thermopower and the resistivity are further increased. The resistivity of graphene at sub-THz frequencies is close to its dc value, so matching graphene detectors to antennas remains a challenge.

A conventional approach to matching is to reduce the graphene device resistance, either by using interdigitated contacts~\cite{Lara-Avila2019,Jumaah2023_interdigitated}, or multiple parallel channels~\cite{Hemmetter2026,Jiang_microstructure_THz}, or by reducing the contact resistivity~\cite{Qin_min_contact_resistance}. This approach limits the choice of rectifier geometries and operating principles. A less common alternative is to use a high-impedance antenna, the typical example being a nanogap antenna coupled to an induced $p$--$n$ junction~\cite{Joint_matched,Castilla2019,Castilla_plasmonic}. This structure relies on indirect capacitive coupling between the antenna and the junction, and the capacitive elements introduce a trade-off between responsivity and bandwidth~\cite{Koppens_6G}.
Although high responsivity and low noise-equivalent power (NEP) have been reported for graphene THz detectors with nanogap antennas, those studies did not provide a direct comparison with other antenna designs such as bow-ties and dipoles. Differences in how groups evaluate responsivity make such comparisons difficult. Few studies have compared different antenna designs for graphene THz detectors, and eventually attributed differences in responsivity to differences in carrier mobility and impurity density, with little dependence on antenna geometry~\cite{Vizbaras2022,Asgari_comparison}.

\begin{figure*}[ht!]
  \centering\includegraphics[width=0.85\linewidth]{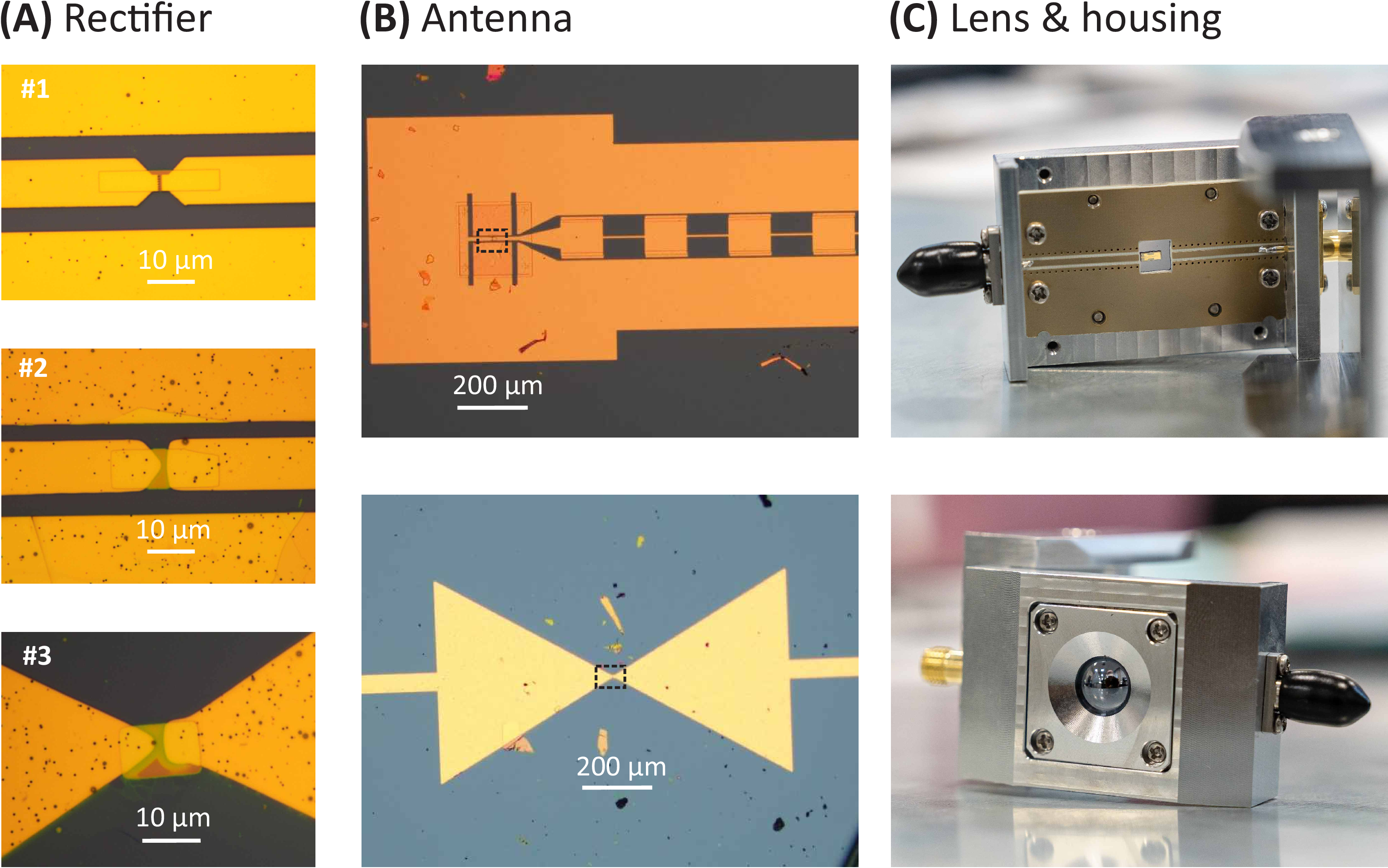}
    \caption{\textbf{Experimental samples.} (A) Micrographs of graphene channels with geometrically inequivalent contacts used for sub-terahertz rectification. Each sample has one flat contact. The opposite contact has multiple wedges in sample \#1 and a single wedge in samples \#2 and \#3. (B) Photographs of the slot antenna (top) and bow-tie antenna (bottom) coupled to the graphene rectifiers. The metal sections to the right of the slot antenna were used to transmit modulated signals in an earlier study~\cite{Titova2026} and are outside the scope of the present study. (C) Metal housing for the graphene sub-THz detector, with a silicon lens attached to the back of the detector and wiring for signal readout.
    }
	\label{Fig-samples}
\end{figure*}

Here, we present a high-impedance antenna coupled to a two-terminal graphene sub-THz rectifier and compare its spectral response with that of a rectifier coupled to a conventional bow-tie antenna. The responsivity of the high-impedance structure is up to 50 times that of the bow-tie device, with the largest enhancement near the resonant frequency of 160 GHz.
The rectifying element is a graphene channel with geometrically inequivalent contacts~\cite{Semkin2025,Jiang_microstructure_THz}. It relies on asymmetric carrier heating by the radiation producing zero-bias photovoltage through the photothermoelectric effect. The rectifier is free of parasitic capacitances and does not require an induced $p$--$n$ junction.
The high-impedance antenna consists of an H-shaped slot in a wide metal pad, with the rectifier at its center. The use of narrow slots in wide metal pads builds on studies of metal--graphene metasurfaces with enhanced absorbance~\cite{Jadidi2015a,Tretyakov_salisbury,Chen_salisbury,Kapralov2026} and extends this approach to full-fledged sub-THz receivers. We find that slot-coupled rectifiers have a higher response than bow-tie-coupled rectifiers even at the same resistance mismatch factor because of the greater directivity of the slot antenna toward the substrate.

\begin{figure*}[ht!]
  \centering\includegraphics[width=1.0\linewidth]{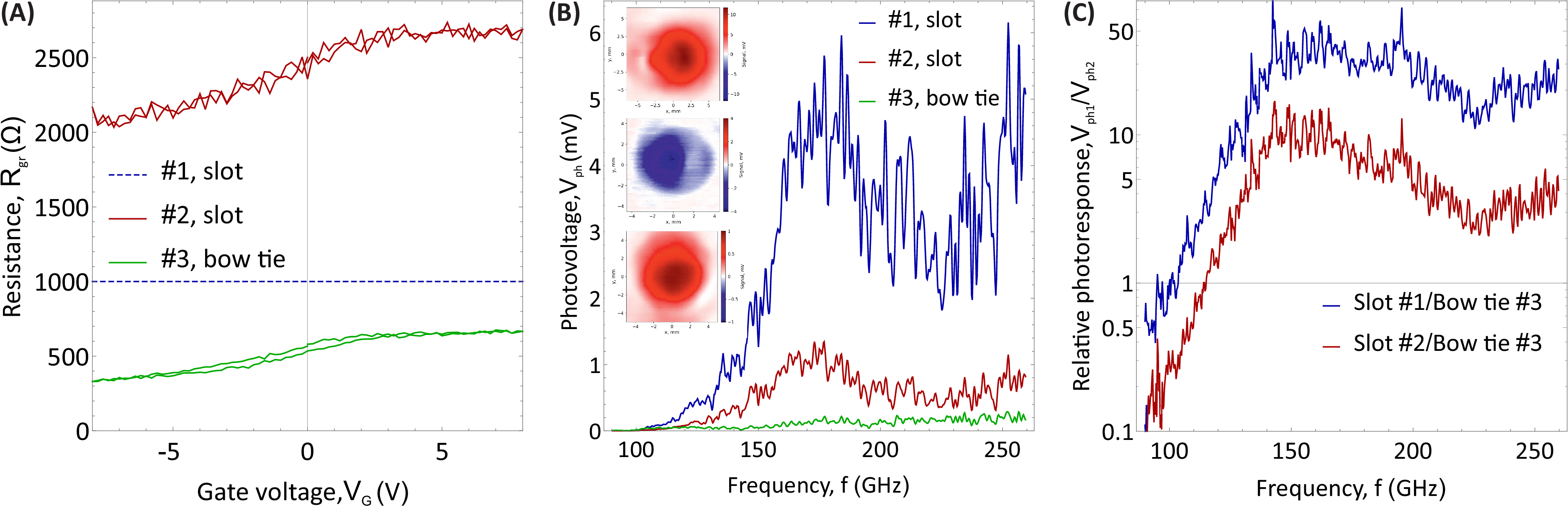}
    \caption{\textbf{Electrical and sub-terahertz characterization of the samples.} (A) Sample resistance as a function of gate voltage. Sample numbers are as in Fig.~\ref{Fig-samples}(A). Sample \#1, which has a slot antenna, cannot be gated. Its fixed resistance of 1 k$\Omega$ is shown by the dashed blue line. (B) Frequency-dependent photoresponse of the three samples under illumination from a tunable backward-wave oscillator. The gate voltages for samples \#2 and \#3 were set to maximize the photoresponse at a single frequency. The inset shows photovoltage maps recorded by scanning the sub-THz beam across each sample. (C) Ratio of the photoresponse of each slot-coupled sample to that of the bow-tie-coupled sample (logarithmic scale).
    }
	\label{Fig-el-opt}
\end{figure*}

{\it Experimental results.} The sub-terahertz rectifiers under study 
consist of a graphene channel with contacts made of the same metal but with different shapes. As shown in Fig.~\ref{Fig-samples}(A), one contact is wedge-shaped and the other is flat. The lack of inversion symmetry allows rectification and a photocurrent at zero bias. Microscopically, the power density associated with Joule heating by a high-frequency current differs between the source and drain ends of the asymmetric channel. This gives rise to a hot-carrier photothermoelectric effect along the channel. The physics and modeling of such geometric detectors are described in detail elsewhere~\cite{Semkin2025,Titova2026}. {Detectors in which the asymmetry lies in the geometry of the {\it channel} itself are often referred to as ballistic rectifiers~\cite{Auton2017,Viti_ballistic_rectifiers}. The proposed rectification mechanism involves asymmetric reflection of charge carriers at the sample boundaries. Transport in the samples studied here is unlikely to be ballistic at room temperature. The possible thermoelectric contribution to the photovoltage in ballistic rectifiers also remains an open question.} All samples consist of exfoliated, hBN-encapsulated graphene on moderately doped Si substrates ($\rho_{\rm Si} \approx 60$ $\Omega\cdot$cm) that act as back gates. The substrates are cut into rectangles with dimensions of $\sim 7$ mm, and the back of each substrate is glued to a hemispherical silicon lens 12 mm in diameter. The detector--lens assembly is mounted in a metallized box containing a printed circuit board and macroscopic metal contacts. The final assembly is shown in Fig.~\ref{Fig-samples}(C) and is identical for all detectors.

The antennas are the only intentional difference between the detectors.
The two samples at the top of Fig.~\ref{Fig-samples}(A) use the slot antenna shown at the top of Fig.~\ref{Fig-samples}(B). One rectifier contact passes through a slit in a wide metal pad, and the pad itself serves as the second contact. Together, the contacts form a transmission line designed to have an impedance of 50~$\Omega$ for readout of modulated signals, as discussed previously~\cite{Titova2026}. The third sample, shown at the bottom of Fig.~\ref{Fig-samples}(A), has a conventional bow-tie antenna with an opening angle of $\theta=60^\circ$ and an end-to-end length of $l=1$ mm.

Before comparing the sub-THz performance of rectifiers with different antennas, we measured their two-terminal resistance under ambient conditions. The results are shown in Fig.~\ref{Fig-el-opt}(A). Sample \#1 has a resistance of $R_{\rm gr}\approx1$ k$\Omega$ and cannot be gated because of unintentional breakdown of the SiO$_2$ layer. The resistance of sample \#2 varies between 2.1 and 2.7 k$\Omega$ over the $\pm8$ V gate voltage range. Over the same range, the resistance of sample \#3, the only sample with a bow-tie antenna, varies from 0.3 to 0.65 k$\Omega$.

We recorded the sub-terahertz photovoltage under illumination from a backward-wave oscillator (BWO) whose frequency was tuned from 100 to 250 GHz by varying the drive current. The average BWO power ranged from 1 to 10 mW. The first lens collimated the BWO radiation, which then passed through a mechanical chopper used for lock-in measurements, a wire polarizer, and a beam splitter. A second lens focused the larger fraction of the power ($\sim$90\%) onto the sample. The smaller fraction ($\sim$10\%) was focused onto a reference detector (Golay cell) with a frequency-independent response. The Golay cell tracked changes in BWO intensity as the drive current varied. The relative photoresponse can be determined independently of this reference signal. For detectors \#2 and \#3, the gate voltage was adjusted within the $\pm8$ V range (limited by gate leakage) to maximize the photoresponse at a single frequency. For each detector, the voltage was then held constant during the frequency sweep. In each of the three samples, the photovoltage retained its sign as the beam was scanned, as shown in the inset of Fig.~\ref{Fig-el-opt}(B). This is an indication of pronounced internal asymmetry in each detector.

\begin{figure*}[ht!]
  \centering\includegraphics[width=1.0\linewidth]{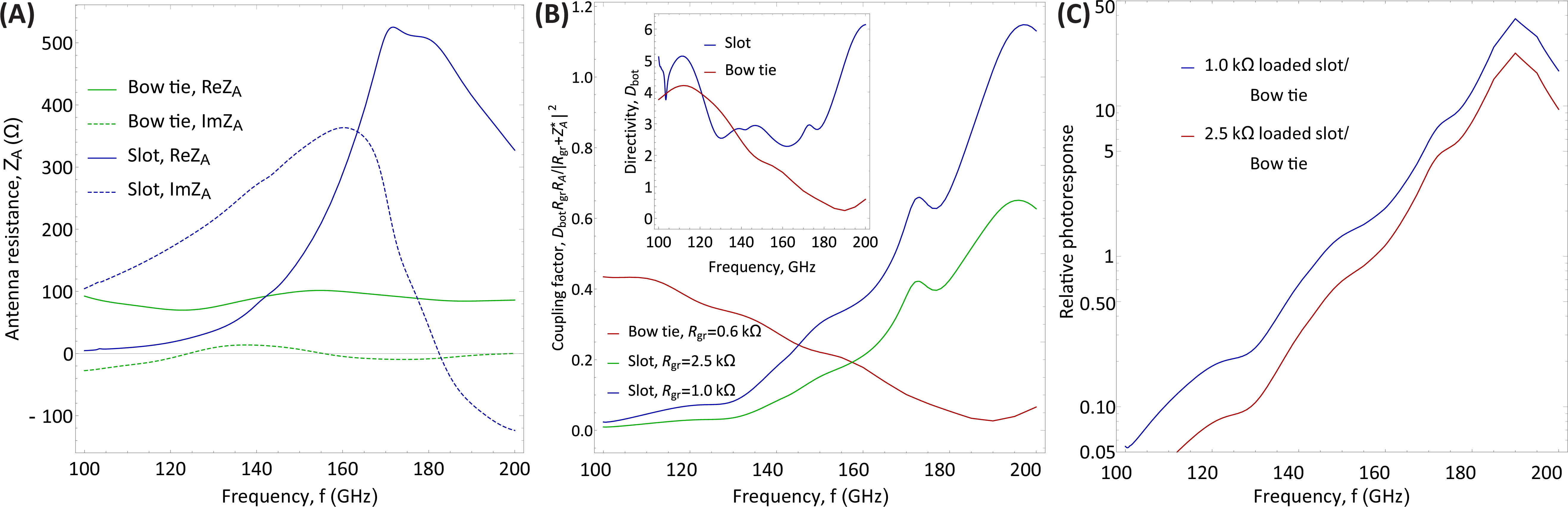}
    \caption{\textbf{Modeling of sub-THz antennas for graphene detectors.} (A) Simulated spectra of the antenna impedance $Z_A$ for slot and bow-tie antennas with the dimensions used in the experiment. Solid and dashed lines show the real and imaginary parts, respectively. (B) Coupling factors for the three samples with their respective antennas, defined as $D_{\rm bot} R_{\rm gr}R_{\rm A}/|R_{\rm gr}+Z_{\rm A}^*| $, where $D_{\rm bot}$ is the directivity toward the substrate and $R_{\rm gr}$ is the resistance of the graphene rectifier. The inset shows the directivity spectra. (C) Ratios of the photoresponse of each slot-coupled sample (resistances of $2.5$ k$\Omega$ and $1.0$ k$\Omega$) to that of the bow-tie-coupled sample, calculated from the corresponding coupling factors.
    }
	\label{Fig-theory}
\end{figure*}

Figure~\ref{Fig-el-opt}(B) shows the measured photovoltage spectra of the three antenna-coupled graphene rectifiers. The spectrum of bow-tie-coupled rectifier \#3 (green line) is relatively flat, with a photovoltage magnitude between 0.05 and 0.2 mV over the 150--250 GHz range. The spectra of slot-coupled rectifiers \#1 and \#2 have a pronounced peak at $f_1\approx175$ GHz, followed by a rapid drop and a secondary peak at $f_2 \approx 250$ GHz (not fully resolved because of the limited tuning range of the BWO). The irregular structure of the spectra is reproducible. It arises from strong variations in BWO output power as the drive current is swept. The responsivity spectra $R_V(f) = V_{\rm ph}(f)/P(f)$ can be determined for all three devices using the power spectrum $P(f)$ recorded with the Golay cell (see Sec.~I of the Supplementary Information). The relative photoresponse of rectifiers with different antenna designs can be determined independently of the source power spectrum $P(f)$. Figure~\ref{Fig-el-opt}(C) shows the ratio of the photovoltage of each slot-coupled device to that of the bow-tie-coupled device. Both slot-coupled devices have a higher photovoltage than the bow-tie device at almost all frequencies, except at the lowest frequencies ($f\lesssim 120$ GHz). The photovoltage of slot-coupled device \#1, with a relatively low channel resistance of $R_{\rm gr}\approx1.0$ k$\Omega$, exceeds that of the bow-tie device by a factor of up to 50. For slot-coupled device \#2, with $R_{\rm gr}\approx2.5$ k$\Omega$, the enhancement factor reaches $\sim10$ at $f_1^*\approx 160$ GHz. We use electromagnetic modeling to examine how these differences in photoresponse depend on antenna design and channel resistance.

{\it Electromagnetic modeling.} Three multiplicative factors determine the efficiency of antenna-mediated power transfer from free-space radiation to the rectifier. The first is the impedance mismatch factor $q$ for a graphene rectifier of resistance $R_{\rm gr}$ coupled to an antenna of complex impedance $Z_A$. It equals unity when the antenna reactance vanishes (${\rm Im}Z_A=0$) and the resistances are equal ($R_{\rm gr}={\rm Re}Z_A$). For an equivalent circuit consisting of a voltage source with internal impedance $Z_A$ and a load of resistance $R_{\rm gr}$, the mismatch factor is
\begin{equation}
    q=\frac{4R_{\rm gr}{\rm Re}Z_A}{|R_{\rm gr}+Z_A^*|^2}.
\end{equation}
The second factor is the directivity $D(\theta,\phi)$, where $\theta$ and $\phi$ are the polar and azimuthal angles. Both $Z_A$ and $D(\theta,\phi)$ can be determined from an electromagnetic simulation in which the transmitting antenna is driven by a current source $I$. The total radiated power $P_{\rm rad} = I^2{\rm Re}Z_A/2$ determines the radiation resistance, and the power radiated per unit solid angle determines the directivity $D(\theta,\phi) = 4\pi P^{-1}(dP/d\Omega)$. By reciprocity, the same directivity applies in reception. The third factor is the polarization efficiency $0<p<1$. We do not consider it further because the incident radiation is polarized along the preferred axis of the antenna in this experiment. 
In what follows, we focus on the dimensionless coupling factor including both the impedance mismatch and directivity
\begin{equation}
   F = \frac{4R_{\rm gr}{\rm Re}Z_A}{|R_{\rm gr}+Z_A^*|^2} D(\theta,\phi).
\end{equation}

The calculated complex impedances of the two antennas are shown in Fig.~\ref{Fig-theory}(A). The bow-tie antenna has a nearly constant resistance $R_A\approx100$ $\Omega$ and negligible reactance over the 100--200 GHz range. This behavior is expected for broadband bow-tie antennas with a wide flare angle, as the varying width of the bow-tie allows it to host multiple electromagnetic modes. The slot antenna shows a resonance at 170 GHz, where the radiation resistance is maximized and the reactance crosses zero.

In all three devices, the graphene resistance exceeds the radiation resistance of the antenna. The resistance ratios $R_{\rm gr}/{\rm Re}Z_A$ at 170 GHz are 1.9, 4.8, and 6.3 for devices \#1, \#2, and \#3, respectively. From these ratios, one would expect the responsivity of bow-tie detector \#3 to be about 25\% lower than that of slot-coupled detector \#2. The measured responsivity of detector \#2 is higher than that of detector \#3 by a factor of about ten.

To examine this difference, we compare the directivities of the slot and bow-tie antennas. Simulations show that both radiation patterns are highly anisotropic and directed toward the substrate. This anisotropy is more pronounced for the slot antenna. The inset in Fig.~\ref{Fig-theory}(B) shows the directivity toward the substrate, $D_{\rm bot}$. At 170 GHz, it reaches 3 for the slot antenna and is only 0.8 for the bow-tie. Directivity thus contributes substantially to the difference in coupling between the two antennas, alongside the impedance mismatch factor $q$. The calculated frequency-dependent coupling factors are shown in Fig.~\ref{Fig-theory}(B).

Figure~\ref{Fig-theory}(C) shows the full spectra of the simulated coupling ratios. The maximum ratios are 38 for device \#1 relative to device \#3 and 22 for device \#2 relative to device \#3, both at 190 GHz. The measured responsivity ratios peak at 50 and 10, respectively, at 160 GHz. We consider the agreement satisfactory given the simplifying assumptions of the model. First, we assume the same responsivity per unit power absorbed in the graphene channel for all devices, although this quantity can vary with channel geometry. Second, we assume an infinitely thick substrate, which may not capture all the electrodynamic effects of the finite substrate and attached lens.

To conclude, we have proposed and experimentally validated a high-impedance slot antenna design for graphene sub-terahertz detectors. The antenna consists of an H-shaped slot in a metal sheet with a two-terminal asymmetric graphene rectifier placed at its center. The measured photovoltage spectra show a higher response for the slot-coupled devices than for the device with a conventional broadband bow-tie. This difference persists even for nearly equal rectifier-to-antenna resistance ratios $R_{\rm gr}/{\rm Re}Z_A$ and is explained by the greater directivity of the slot antenna toward the substrate. The proposed antenna design can also be applied to other two-dimensional and thin-film materials with high sheet resistance, including gapped bilayer graphene~\cite{Titova_ultralow}, graphene-based Moir\'e superlattices~\cite{Knap_Moire,Elesin2026}, mercury telluride quantum wells~\cite{HgTe_THz}, and vanadium dioxide~\cite{VO2_THz}.


{\it Acknowledgements.} The devices were fabricated using the equipment of the Center of Shared Research Facilities (MIPT).

{\it Funding.} The work of D.S. and E.T. (modeling and optoelectronic measurements) was supported by Russian Science Foundation grant 21-79-20225-P. Y.G., A.K., M.K., and E.T. were supported by the internal funding program of the Center for Neurophysics and Neuromorphic Technologies.

{\it Data availability.} The data supporting this study are available in the article and its Supplementary Information or from the corresponding authors upon reasonable request.

{\it Competing interests.} The authors declare no competing interests.

\bibliography{Bibliography.bib}

\end{document}